%% file: main.tex
\documentclass[conference]{IEEEtran}
\IEEEoverridecommandlockouts

\usepackage{cite}
\usepackage{amsmath,amssymb,amsfonts}
\usepackage{algorithmicx}
\usepackage{graphicx}
\usepackage{textcomp}
\usepackage{xcolor}
\usepackage{booktabs}
\def\BibTeX{{\rm B\kern-.05em{\sc i\kern-.025em b}\kern-.08em
    T\kern-.1667em\lower.7ex\hbox{E}\kern-.125emX}}

\usepackage{authblk}
\usepackage{algorithm}
\usepackage{algpseudocode}

\usepackage[colorlinks=true, linkcolor=blue, citecolor=blue, urlcolor=blue]{hyperref}

\graphicspath{{/}}
\input{numbers}

\begin{document}

\title{CORDIS-Track: Tracking-Aware Coordinated Resource Allocation for Distributed Cell-Free ISAC
\thanks{This work was supported by the National Science Foundation (NSF) under Grant CCF-2322191.}
}

\input{authors}

\maketitle

\input{abstract_v1}

\input{sec_1_intro}

\input{sec_2_system_model}

\input{sec_3_cordis_track}

\input{sec_4_results}

\input{sec_5_conc}

\bibliographystyle{IEEEtran}
\bibliography{ref}

\end{document}

%% file: authors.tex

\author[1]{Mehdi Zafari}
\author[2]{Rang Liu}
\author[1]{A. Lee Swindlehurst}
\affil[1]{University of California, Irvine, CA, USA}
\affil[2]{Institute for Digital Communications, Friedrich-Alexander-Universität Erlangen-Nürnberg, Germany}

%% file: abstract_v1.tex

\begin{abstract}
In cell-free integrated sensing and communication (ISAC) networks, distributed access points (APs) can track moving targets while serving users. A high signal-to-clutter-plus-noise ratio (SCNR) in a single slot does not guarantee reliable tracking over time. Missed detections can compound tracking uncertainty over successive slots, even when the sensing conditions in a slot are favorable. We propose CORDIS-Track, a distributed framework that coordinates beamforming and power allocation using the predicted error covariance of each track. In each slot, it weights each sensing link by the expected reduction in position uncertainty per unit of additional measurement information. A consensus alternating direction method of multipliers (ADMM) algorithm coordinates the APs under per-user signal-to-interference-plus-noise ratio (SINR) requirements and per-AP power limits. In simulations with 2 to 12 drones, CORDIS-Track reduces track failures by 58\% to 64\% relative to CORDIS-ADMM, our earlier method that weights all targets equally, and by 20\% to 36\% relative to a baseline that balances the SCNR across targets, with comparable coordination overhead and the SINR constraints met in at least 99.86\% of the slots. It also reduces the tracking error for frequently tracked targets and performs within 2.0 percentage points of a centralized solution on the same episodes.
\end{abstract}


%% file: sec_1_intro.tex

\section{Introduction}
\label{sec:intro}

Integrated sensing and communication (ISAC) allows sixth-generation (6G) networks to sense the environment with the spectrum and hardware used for communication~\cite{Liu2022isacSurvey, Rang2026multi-domain}.
In cell-free massive MIMO, many distributed access points (APs) cooperate to jointly serve multiple users (UEs)~\cite{Demir2021foundationsCF}.
The same APs can act as illuminators and receivers for multistatic sensing, which improves the observability of the targets and reduces the effect of radar cross-section (RCS) fluctuations~\cite{Behdad2024multistatic}.

Recent work on cell-free ISAC has studied the clustering and scheduling of APs at the medium access control (MAC) layer (see e.g.~\cite{Zafari2026Assent}). At the physical (PHY) layer, CORDIS~\cite{Zafari2026CordisTWC, Zafari2025ConfAsilomar} coordinates beamforming and power allocation under imperfect channel state information (CSI), clutter, and limited fronthaul. These methods optimize sensing metrics for a single slot, such as the expected signal-to-clutter-plus-noise ratio (SCNR)~\cite{Zafari2026CordisTWC}, the sensing signal-to-noise ratio~\cite{Demirhan2025jsc}, or the Cram\'{e}r--Rao bound~\cite{Meng2025cooperative}, and treat each slot independently.
Moving targets, however, must be tracked over multiple slots. A resource allocation that ignores the tracks may provide little power to a target in a deep fade or with a poor bistatic geometry for several slots, until its track is lost.
Radar studies have examined power allocation for target localization in distributed systems~\cite{Godrich2011power} and beam and power allocation for tracking multiple targets~\cite{Yan2015multibeam}. In vehicular ISAC, Liu et al.~\cite{Liu2020predictive} use predicted vehicle states to steer communication beams from a single roadside unit. None of these studies address how multiple distributed APs coordinate target tracking and communication under per-UE quality-of-service (QoS) and fronthaul constraints.

In this paper, we propose CORDIS-Track, a tracking-aware coordinated beamforming and power allocation framework for multi-target cell-free ISAC, focused on airborne targets, and based on the clustering decisions from a higher layer (e.g.,~\cite{Zafari2026Assent}). The key aspects of the proposed framework are as follows.
\begin{itemize}
\item We model the closed loop between an extended Kalman filter (EKF) at a central processing unit (CPU) and the SCNR after space-time adaptive processing (STAP) with Swerling-I detection, and we derive closed-form urgency weights from the sensitivity of the posterior position error.
\item Each transmit AP computes its array response by averaging over the predicted angular distribution of the target, and the clutter at each receive AP is weighted according to the urgency of the targets it serves.
\item We solve the per-slot coordination problem via consensus alternating direction method of multipliers (ADMM) using a temporal warm start. Its local and central updates are solved exactly, and the size of its fronthaul messages is independent of the number of antennas.
\end{itemize}
Simulations show that CORDIS-Track has up to \res{red-ta-max}\% fewer track failures than the time-agnostic CORDIS-ADMM (\!\!\cite{Zafari2026CordisTWC}, Algorithm~2) with a comparable overhead; about two-thirds of this gain can also be obtained by balancing the SCNRs.

%% file: sec_2_system_model.tex

\section{System and Closed-Loop Tracking Model}
\label{sec:system_model}

A CPU coordinates $N_{\mathrm{ap}}$ APs over a fronthaul network in a star topology.
The APs serve $N_{\mathrm{ue}}$ single-antenna UEs, indexed by $u \in \mathcal{U}$, and track $N_t$ targets, indexed by $t \in \mathcal{T}$, over slots $n$ of duration $\Delta T$. In each slot, a scheduler~\cite{Zafari2026Assent} divides the APs into a transmit set $\mathcal{A}_t$ and a receive set $\mathcal{A}_r$, with $M_t$ and $M_r$ antennas per AP, and assigns target subsets $\mathcal{T}_{a_t}, \mathcal{T}_{a_r} \subseteq \mathcal{T}$ to the APs. The illuminators and the receive APs of target $t$ are $\mathcal{A}_t(t) = \{a_t : t \in \mathcal{T}_{a_t}\}$ and $\mathcal{A}_r(t) = \{a_r : t \in \mathcal{T}_{a_r}\}$. We omit the slot index $n$ where this causes no ambiguity.

\subsection{Target Dynamics}

Each target flies at a known altitude. The state of target $t$ is $\mathbf{x}_t[n] = [\mathbf{p}_t^\top, \mathbf{v}_t^\top]^\top \in \mathbb{R}^4$, where $\mathbf{p}_t$ and $\mathbf{v}_t$ are its horizontal position and velocity; ranges and angles are computed in three dimensions (3D). The state follows the constant-velocity model $\mathbf{x}_t[n] = \mathbf{F}\mathbf{x}_t[n-1] + \mathbf{q}_t[n]$, $\mathbf{q}_t[n] \sim \mathcal{N}(\mathbf{0}, \mathbf{Q}_t)$, with
\begin{equation}
\mathbf{F} = \begin{bmatrix} 1 & \Delta T \\ 0 & 1 \end{bmatrix} \otimes \mathbf{I}_2, \quad
\mathbf{Q}_t = \sigma_{a,t}^2 \begin{bmatrix} \frac{\Delta T^3}{3} & \frac{\Delta T^2}{2} \\ \frac{\Delta T^2}{2} & \Delta T \end{bmatrix} \otimes \mathbf{I}_2,
\end{equation}
where $\sigma_{a,t}^2$ is the power spectral density of the white acceleration noise~\cite{BarShalom2001}.
At the start of slot $n$, the EKF at the CPU computes the prediction $\hat{\mathbf{x}}_t[n|n-1] = \mathbf{F}\hat{\mathbf{x}}_t[n-1|n-1]$ and its covariance $\mathbf{P}_t[n|n-1] = \mathbf{F}\mathbf{P}_t[n-1|n-1]\mathbf{F}^\top + \mathbf{Q}_t$. The predicted azimuth $\hat{\phi}_{a,t}$ of target $t$ seen from AP $a$ follows from $\hat{\mathbf{p}}_t[n|n-1]$.
To first order, its variance is $\sigma_{\phi,a,t}^2 = \mathbf{g}_{a,t}^\top \, \mathbf{P}_{t,\mathrm{pos}} \, \mathbf{g}_{a,t}$, where $\mathbf{P}_{t,\mathrm{pos}}$ is the $2 \times 2$ position block of the covariance matrix $\mathbf{P}_t[n|n-1]$, and vector $\mathbf{g}_{a,t} = [-\Delta_y, \Delta_x]^\top / (\Delta_x^2 + \Delta_y^2)$, with $[\Delta_x, \Delta_y]^\top = \hat{\mathbf{p}}_t[n|n-1] - \mathbf{p}_a$, is the gradient of the azimuth with respect to the position.

\subsection{ISAC Signal Model, SINR, and SCNR}

The precoders are optimized for one coherence block per slot. In this block, uplink training provides transmit AP $a_t$ with the linear minimum mean-square error (MMSE) channel estimates $\hat{\mathbf{h}}_{a_t u}$ and their error covariances $\tilde{\mathbf{R}}_{a_t u}$, under the correlated Rician model of~\cite{Zafari2026CordisTWC}. AP $a_t$ transmits $\mathbf{W}_{a_t}\mathbf{s}[\tau]$ over $\tau_d$ symbols.
The precoder $\mathbf{W}_{a_t} = [\mathbf{W}_{a_t}^{(c)}, \mathbf{W}_{a_t}^{(s)}] \in \mathbb{C}^{M_t \times D}$, with $D = N_{\mathrm{ue}} + N_t$, contains the communication beams $\mathbf{w}_{a_t u}^{(c)}$ and the beams $\mathbf{w}_{a_t t}^{(s)}$ of the $N_t$ sensing streams. The entries of $\mathbf{s}[\tau]$ are i.i.d.\ with zero mean and unit power, and $\|\mathbf{W}_{a_t}\|_F^2 \le P_{\max}$. Conditioned on the channel estimates, the signal-to-interference-plus-noise ratio (SINR) of UE $u$ is~\cite[Eq.~(27)]{Zafari2026CordisTWC}
\begin{equation}
\label{eq:sinr_u}
\mathrm{SINR}_u = \frac{|\sum_{a_t} \hat{\mathbf{h}}_{a_t u}^H \mathbf{w}_{a_t u}^{(c)}|^2}{I_u + \sum_{a_t} \mathrm{tr}(\mathbf{W}_{a_t}^H \tilde{\mathbf{R}}_{a_t u} \mathbf{W}_{a_t}) + \sigma_n^2},
\end{equation}
where $I_u = \sum_{j \neq u} |\sum_{a_t} \hat{\mathbf{h}}_{a_t u}^H \mathbf{w}_{a_t j}^{(c)}|^2 + \sum_{t} |\sum_{a_t} \hat{\mathbf{h}}_{a_t u}^H \mathbf{w}_{a_t t}^{(s)}|^2$ is the interference from other UEs and the sensing beams, the trace term is due to CSI errors, and $\sigma_n^2$ is the noise power.

Each receive AP applies STAP over the $\tau_d$ symbols~\cite{Zafari2026CordisTWC}. Because the target angle is uncertain, transmit AP $a_t$ estimates its expected illumination of target $t$ by $\bar{\mathbf{A}}_{a_t,t} = \mathbb{E}_{\phi}[\mathbf{a}_{a_t}(\phi)\mathbf{a}_{a_t}^H(\phi)]$, where $\phi \sim \mathcal{N}(\hat{\phi}_{a_t,t}, \sigma_{\phi,a_t,t}^2)$. We approximate the expectation using a $Q$-point Gauss--Hermite quadrature with nodes $\xi_q$, weights $\lambda_q$, and $\phi_q = \hat{\phi}_{a_t,t} + \sqrt{2}\sigma_{\phi,a_t,t}\xi_q$:
\begin{equation}
\label{eq:tapered_A}
\bar{\mathbf{A}}_{a_t,t} \approx \frac{1}{\sqrt{\pi}} \sum\nolimits_{q=1}^{Q} \lambda_q \mathbf{a}_{a_t}(\phi_q)\mathbf{a}_{a_t}^H(\phi_q).
\end{equation}
The matrix $\bar{\mathbf{A}}_{a_t,t} \succeq \mathbf{0}$ widens the illumination when the track is uncertain and tends to the rank-one matrix $\mathbf{a}_{a_t}\mathbf{a}_{a_t}^H$ of~\cite{Zafari2026CordisTWC} as $\sigma_{\phi,a_t,t} \to 0$. In contrast to the closed-form covariance matrix taper of~\cite{Guerci1999cmt}, \eqref{eq:tapered_A} remains accurate for large angular spreads; for $Q = 32$ and $M_t = 16$, its relative error is below $2 \times 10^{-3}$ for $\sigma_{\phi,a_t,t} \le 25^\circ$. For spatially white clutter (spatially colored clutter can be handled as in~\cite{Zafari2026CordisTWC}), the SCNR of target $t$ after STAP at $a_r \in \mathcal{A}_r(t)$ is~\cite[Eq.~(37)]{Zafari2026CordisTWC} 
\begin{equation}
\label{eq:scnr}
m_{a_r,t}(\mathbf{W}) = \tau_d M_r \, E_{a_r,t}(\mathbf{W}) / d_{a_r}(\mathbf{W}),
\end{equation}
assuming $\|\mathbf{a}_{a_r}\|^2 = M_r$, where $E_{a_r,t}(\mathbf{W}) = \sum_{a_t \in \mathcal{A}_t(t)} \tilde{\alpha}_{a_t a_r,t} \mathrm{tr}(\mathbf{W}_{a_t}^H \bar{\mathbf{A}}_{a_t,t} \mathbf{W}_{a_t})$ is the target illumination, $\tilde{\alpha}_{a_t a_r,t}$ is the bistatic path loss multiplied by the average RCS, $d_{a_r}(\mathbf{W}) = \sigma_{\mathrm{clt}}^2 c_{a_r}(\mathbf{W}) + \sigma_n^2$ is the clutter-plus-noise power, $c_{a_r}(\mathbf{W}) = \sum_{a_t} \mathrm{tr}(\mathbf{W}_{a_t}^H \mathbf{C}_{a_t a_r} \mathbf{W}_{a_t})$, and $\mathbf{C}_{a_t a_r}$ is the transmit clutter covariance of AP $a_t$ toward $a_r$. As in~\cite{Zafari2026CordisTWC}, the echo power includes the power from all sources that illuminate the target. The returns from different illuminators are resolved in delay and add noncoherently, with one Swerling-I fluctuation per target and slot.

\subsection{Measurement Model and Tracking Update}
Receive AP $a_r \in \mathcal{A}_r(t)$ measures $\mathbf{y}_{a_r,t} = \mathbf{h}_{a_r,t}(\mathbf{x}_t) + \mathbf{e}_{a_r,t}$, which contains the bistatic range $\|\mathbf{p}_t - \mathbf{p}_{a^\star}\| + \|\mathbf{p}_t - \mathbf{p}_{a_r}\|$, the azimuth angle of arrival (AoA), and the bistatic range rate $\mathbf{v}_t^\top(\mathbf{u}_{a^\star,t} + \mathbf{u}_{a_r,t})$. The ranges are computed using the 3D positions of the target and APs, and $\mathbf{u}_{a,t}$ is the horizontal part of the unit vector from AP $a$ to target $t$. Echoes from different transmit APs arrive with different delays and Doppler shifts. The range and the range rate are therefore referenced to one primary illuminator $a^\star = a^\star(t, a_r) \in \mathcal{A}_t(t)$, the transmit AP with the largest $\tilde{\alpha}_{a_t a_r,t}$. We model the error as $\mathbf{e}_{a_r,t} \sim \mathcal{N}(\mathbf{0}, \mathbf{R}_{a_r,t})$ using the Cram\'{e}r--Rao bound:
\begin{equation}
\label{eq:meas_cov}
\mathbf{R}_{a_r,t} = \frac{\mathbf{J}_0^{-1}}{\mathrm{SCNR}_{a_r,t}}, \ \ \mathbf{J}_0 = 8\pi^2 \mathrm{diag}\biggl(\frac{B_{\mathrm{rms}}^2}{c_0^2}, \frac{r^2}{2\lambda^2}, \frac{T_{\mathrm{rms}}^2}{\lambda^2}\biggr),
\end{equation}
where $\mathrm{SCNR}_{a_r,t}$ is the realized SCNR of all illuminators of target $t$ at $a_r$, including the processing gain over $\tau_d$ and $M_r$, $c_0$ is the speed of light, and $\lambda$ is the wavelength. The matrix $\mathbf{J}_0$ is the Fisher information at unit SCNR for a waveform with root-mean-square bandwidth $B_{\mathrm{rms}}$ and duration $T_{\mathrm{rms}}$, and for the azimuth of a uniform circular array of radius $r$ at low elevation.
For simplicity, each receive AP uses one measurement vector per target. The combined realized \(\mathrm{SCNR}_{a_r,t}\) from all assigned illuminators sets the measurement precision, while the primary transmit-receive pair defines the bistatic range and range rate.

In the simulations, the realized SCNR is drawn at the true target position from the Swerling-I (exponential) distribution. A detection $\mathrm{SCNR}_{a_r,t} \ge \gamma_{\mathrm{det}}$ occurs with probability $e^{-\gamma_{\mathrm{det}}/m}$ and mean $m$. The algorithm assumes $m=m_{a_r,t}$, the angle-averaged mean in~\eqref{eq:scnr}.
The EKF compares detected and predicted measurements using a 99.9\% \(\chi^2\) gate~\cite{BarShalom2001}. We set \(\delta_{a_r,t}=1\) for an accepted measurement and zero otherwise, define \(\mathbf H_{a_r,t}\) to be the Jacobian of \(\mathbf h_{a_r,t}\) at the predicted state \(\hat{\mathbf x}_t[n|n-1]\), and define \(\mathbf\Omega_{a_r,t}=\mathbf H_{a_r,t}^{\top}\mathbf J_0\mathbf H_{a_r,t}\), so the covariance update is
\begin{equation}
\label{eq:info_update}
\mathbf{P}_t^{-1}[n|n] = \mathbf{P}_t^{-1}[n|n-1] + \textstyle\sum_{a_r \in \mathcal{A}_r(t)} \delta_{a_r,t} \mathrm{SCNR}_{a_r,t} \mathbf{\Omega}_{a_r,t}.
\end{equation}
We assume no false alarms and known data association.
When selecting the beamformers, CORDIS-Track estimates the expected information contribution from receiver \(a_r\) for target \(t\) as \(\iota(m_{a_r,t})\mathbf{\Omega}_{a_r,t}\), where \(m_{a_r,t}\) is the mean SCNR and \(\iota(m)=(m+\gamma_{\mathrm{det}})e^{-\gamma_{\mathrm{det}}/m}\).
This estimate assigns zero information to missed detections and assumes that every detected measurement passes the validation gate.
In the actual EKF update, only measurements that pass the gate contribute information.
A track is dropped from the allocation when its position uncertainty $\sqrt{\mathrm{tr}(\mathbf{P}_{t,\mathrm{pos}}[n|n])}$ exceeds $D_{\max}$ for $K_{\mathrm{loss}}$ consecutive slots. A track can also diverge even though its covariance is small. We count a track as \emph{failed} when its uncertainty or position error exceeds $D_{\max}$ for $K_{\mathrm{loss}}$ consecutive slots, with a separate counter for each criterion.

%% file: sec_3_cordis_track.tex

\section{CORDIS-Track Resource Allocation}
\label{sec:algorithms}

\subsection{Tracking-Urgency Weights}

If $\delta_{a_r,t}\mathrm{SCNR}_{a_r,t}$ in~\eqref{eq:info_update} is replaced by its mean $\iota(m_{a_r,t})$, we obtain the mean-information posterior $\bar{\mathbf{P}}_t^{+}(\mathbf{W}) = (\mathbf{P}_t^{-1}[n|n-1] + \sum_{a_r \in \mathcal{A}_r(t)} \iota(m_{a_r,t}(\mathbf{W}))\mathbf{\Omega}_{a_r,t})^{-1}$.
In each slot, we aim to minimize $\sum_t L_t(\mathbf{W})$, where $L_t(\mathbf{W}) = \mathrm{tr}(\mathbf{D}_t \bar{\mathbf{P}}_t^{+}(\mathbf{W}))$, subject to the QoS and power constraints. With $\mathbf{D}_t = \mathrm{diag}(1,1,0,0)$, $L_t$ is the position MSE of the mean-information posterior in $\mathrm{m}^2$. By Jensen's inequality, it is a lower bound on the expected posterior position MSE.
Minimizing $\sum_t L_t(\mathbf{W})$ is a nonconvex matrix-fractional program, 
so we replace it by a first-order approximation around the CORDIS-Split point $\bar{\mathbf{W}}$~\cite{Zafari2026CordisTWC}, which satisfies the QoS constraints with SCNR $\bar{m}_{a_r,t}$ and posterior $\hat{\mathbf{P}}_t = \bar{\mathbf{P}}_t^{+}(\bar{\mathbf{W}})$. Since $\partial L_t / \partial m_{a_r,t} = -\iota'(\bar{m}_{a_r,t}) \mathrm{tr}(\mathbf{D}_t \hat{\mathbf{P}}_t \mathbf{\Omega}_{a_r,t} \hat{\mathbf{P}}_t)$ at $\bar{\mathbf{W}}$, we define the urgency of link $(t, a_r)$ as
\begin{equation}
\label{eq:urgency}
\tilde{\omega}_{a_r,t} = \mathrm{tr}(\mathbf{D}_t \hat{\mathbf{P}}_t \mathbf{\Omega}_{a_r,t} \hat{\mathbf{P}}_t).
\end{equation}
The urgency is the sensitivity of the position error to the information of link $(t, a_r)$ and is large when the posterior uncertainty is large in the directions that this link observes. Because the sensitivity is evaluated at $\hat{\mathbf{P}}_t$ and not at the prior, targets that are already well illuminated have a lower urgency, while targets that are likely to be missed keep a high urgency through $\iota(\cdot)$. If $\bar{m}_{a_r,t} = 0$ for all $a_r \in \mathcal{A}_r(t)$, then $\hat{\mathbf{P}}_t = \mathbf{P}_t[n|n-1]$, and~\eqref{eq:urgency} becomes $\mathrm{tr}(\mathbf{D}_t \mathbf{P}_t[n|n-1] \mathbf{\Omega}_{a_r,t} \mathbf{P}_t[n|n-1])$. 
For $m \ge \gamma_{\mathrm{det}}$, $\iota'(m)$ lies in $[1, 3/e]$, but $\iota'(m) \to 0$ as $m \to 0$, and this would exclude weakly illuminated targets from the allocation.
To retain weakly illuminated targets, we set $\iota' \equiv 1$.

\subsection{Linearized SCNR and Per-Slot Problem}

We therefore maximize $\sum_t \sum_{a_r \in \mathcal{A}_r(t)} \tilde{\omega}_{a_r,t} m_{a_r,t}(\mathbf{W})$, a modified first-order surrogate of $-\sum_t L_t$ that keeps weakly illuminated links in the allocation. A first-order expansion of~\eqref{eq:scnr} in $(E_{a_r,t}, c_{a_r})$ around $\bar{\mathbf{W}}$ gives the Dinkelbach-type approximation
\begin{equation}
\label{eq:scnr_lin}
m_{a_r,t}(\mathbf{W}) \approx \frac{\tau_d M_r}{\bar{d}_{a_r}} \Big(E_{a_r,t}(\mathbf{W}) - \frac{\bar{E}_{a_r,t}}{\bar{d}_{a_r}} \sigma_{\mathrm{clt}}^2 c_{a_r}(\mathbf{W})\Big) + \mathrm{const},
\end{equation}
where $\bar{E}_{a_r,t} = E_{a_r,t}(\bar{\mathbf{W}})$ and $\bar{d}_{a_r} = d_{a_r}(\bar{\mathbf{W}})$. The clutter is thus penalized in proportion to the nominal signal-to-disturbance ratio. Collecting the terms of each transmit AP $a_t$ gives the per-slot problem as
\begin{equation}
\label{eq:P_global}
\begin{aligned}
\max_{\{\mathbf{W}_{a_t}\}} \ & \textstyle\sum_{a_t \in \mathcal{A}_t} \mathrm{tr}\big(\mathbf{W}_{a_t}^H (\mathbf{M}_{a_t} - \bar{\mathbf{C}}_{a_t}) \mathbf{W}_{a_t}\big) \\
\mathrm{s.t.} \ & \mathrm{SINR}_u \ge \gamma_u \ \forall u, \quad \|\mathbf{W}_{a_t}\|_F^2 \le P_{\max} \ \forall a_t,
\end{aligned}
\end{equation}
where $\mathbf{M}_{a_t} = \sum\limits_{t \in \mathcal{T}_{a_t}} \varpi_{a_t,t} \bar{\mathbf{A}}_{a_t,t}$, $\bar{\mathbf{C}}_{a_t} = \sum\limits_{a_r \in \mathcal{A}_r} \kappa_{a_r} \mathbf{C}_{a_t a_r}$, and
\begin{equation}
\label{eq:weights}
\begin{aligned}
\varpi_{a_t,t} &= \frac{\tau_d M_r}{Z} \sum_{a_r \in \mathcal{A}_r(t)} \frac{\tilde{\omega}_{a_r,t} \tilde{\alpha}_{a_t a_r,t}}{\bar{d}_{a_r}}, \\
\kappa_{a_r} &= \frac{\kappa \tau_d M_r \sigma_{\mathrm{clt}}^2}{Z} \sum_{t : a_r \in \mathcal{A}_r(t)} \frac{\tilde{\omega}_{a_r,t} \bar{E}_{a_r,t}}{\bar{d}_{a_r}^2}.
\end{aligned}
\end{equation}
The factor $Z$ normalizes the weights such that $\sum_{a_t,t} \varpi_{a_t,t} = 1$, which balances them with the ADMM penalty across slots without changing their relative priorities. The value $\kappa = 1$ corresponds to~\eqref{eq:scnr_lin}, and $\kappa > 1$ gives more weight to clutter suppression. In contrast to the global clutter penalty of~\cite{Zafari2026CordisTWC}, the clutter at each receive AP is weighted by the urgency of the targets that it serves.

\subsection{Distributed Solution by Consensus ADMM}

\label{sec:admm}
Problem~\eqref{eq:P_global} has the same structure as the surrogate problem for CORDIS, with $\mathbf{M}_{a_t}$ and $\bar{\mathbf{C}}_{a_t}$ in place of its static echo and clutter terms. We solve it using the consensus ADMM approach of~\cite[Sec.~V]{Zafari2026CordisTWC} in the sharing form of~\cite[Sec.~7.3]{Boyd2011admm}. In iteration $k$, transmit AP $a_t$ solves
\begin{equation}
\label{eq:P_local}
\max_{\|\mathbf{W}\|_F^2 \le P_{\max}} \tilde{U}_{a_t}(\mathbf{W}) - \frac{\rho}{2} \sum_{u} \|\mathbf{l}_{a_t u}(\mathbf{W}) + \boldsymbol{\Sigma}_{a_t u}^{(k)}\|^2,
\end{equation}
where $\tilde{U}_{a_t}(\mathbf{W}) = 2\Re\{\mathrm{tr}(\mathbf{W}_{a_t}^{(k)H}\mathbf{M}_{a_t}\mathbf{W})\} - \mathrm{tr}(\mathbf{W}^H\bar{\mathbf{C}}_{a_t}\mathbf{W})$ is the successive convex approximation (SCA) of the local utility and $\rho$ is the penalty parameter.
The vector $\mathbf{l}_{a_t u}(\mathbf{W}) = [\hat{\mathbf{h}}_{a_t u}^H \mathbf{w}_{u}^{(c)}, \{\hat{\mathbf{h}}_{a_t u}^H \mathbf{w}_{j}^{(c)}\}_{j \neq u}, \{\hat{\mathbf{h}}_{a_t u}^H \mathbf{w}_{t}^{(s)}\}_{t}, \eta_{a_t u}(\mathbf{W})]^\top$, with columns $\{\mathbf{w}_j^{(c)}, \mathbf{w}_t^{(s)}\}$ from $\mathbf{W}$, contains the contributions of AP $a_t$ to the signal and interference of UE $u$, and the amplitude of its CSI error, $\eta_{a_t u}(\mathbf{W}) = \|\tilde{\mathbf{R}}_{a_t u}^{1/2}\mathbf{W}\|_F$. The CSI errors at different APs are independent, so their powers add. We therefore define the aggregate $\mathcal{S}_u = \mathcal{S}(\{\mathbf{l}_{a_t u}\}_{a_t})$, which sums the signal and interference entries over the APs and stacks the error amplitudes in a vector of length $|\mathcal{A}_t|$, whose squared norm is the power of the CSI error. The consensus vector $\mathbf{z}_u = [z_u^{\mathrm{sig}}, \mathbf{z}_u^{\mathrm{int}\top}, \mathbf{z}_u^{\mathrm{err}\top}]^\top$ has the same structure. The term $\boldsymbol{\Sigma}_{a_t u}^{(k)}$ is the share of AP $a_t$ in the broadcast residual $\mathcal{S}_u - \mathbf{z}_u + \boldsymbol{\nu}_u$, where $\boldsymbol{\nu}_u$ is the scaled dual. Each AP corrects a fraction $1/|\mathcal{A}_t|$ of this residual in every entry, whereas in~\cite{Zafari2026CordisTWC} it corrects the full residual of the other APs. This is the sharing ADMM of~\cite[Sec.~7.3]{Boyd2011admm} applied to local vectors in which the error amplitude of each AP occupies its own entry, and the entries of the other APs are zero. With $\bar{\mathbf{z}}_u = \mathcal{S}_u + \boldsymbol{\nu}_u$, the CPU solves the second-order cone projection
\begin{equation}
\label{eq:P_cpu}
\begin{aligned}
\min_{\mathbf{z}_u, \varepsilon_u \ge 0} \ & \tfrac{\rho}{2}\|\mathbf{z}_u - \bar{\mathbf{z}}_u\|^2 + \xi\varepsilon_u \\
\mathrm{s.t.} \ & \sqrt{\gamma_u}\,\big\|[\mathbf{z}_u^{\mathrm{int}\top}, \mathbf{z}_u^{\mathrm{err}\top}, \sigma_n]^\top\big\| \le \Re\{z_u^{\mathrm{sig}}\} + \varepsilon_u, \\
& \Im\{z_u^{\mathrm{sig}}\} = 0, \ \mathbf{z}_u^{\mathrm{err}} \ge \mathbf{0}.
\end{aligned}
\end{equation}

The size of~\eqref{eq:P_cpu} does not depend on $M_t$ or $M_r$. The slack $\varepsilon_u$ is handled by the method of multipliers with an adaptive penalty $\xi$, which also absorbs the factor $|\mathcal{A}_t|$ of the sharing form. The CPU then updates $\boldsymbol{\nu}_u \leftarrow \boldsymbol{\nu}_u + \mathcal{S}_u - \mathbf{z}_u$, and $\rho$ is adapted by residual balancing~\cite{Boyd2011admm}, with $\boldsymbol{\nu}_u$ rescaled accordingly. At the AP, the convex amplitude $\eta_{a_t u}$ is replaced by its tangent $\Re\{\mathrm{tr}(\mathbf{W}_{a_t}^{(k)H}\tilde{\mathbf{R}}_{a_t u}\mathbf{W})\}/\eta_{a_t u}(\mathbf{W}_{a_t}^{(k)})$, which is exact at $\mathbf{W}_{a_t}^{(k)}$. Problem~\eqref{eq:P_local} is then a convex quadratically constrained quadratic program (QCQP). Both subproblems are solved to numerical precision, \eqref{eq:P_local} as a trust-region problem and~\eqref{eq:P_cpu} by a scalar root search. ADMM stops when the best QoS-feasible iterate has improved the objective by less than 0.1\% over the last 30 rounds, or after $n_{\max}$ rounds. The first test is applied only at QoS-feasible iterates. ADMM returns the best QoS-feasible point among its iterates, its starting point, and the CORDIS-Split point. If none of them is feasible, it returns the one with the largest minimum SINR.

\emph{Temporal warm start:} The channel estimates change in every slot, so the warm start reuses only quantities that change slowly. Each AP initializes $\mathbf{W}_{a_t}^{(0)}$ with the sensing powers of the previous slot and gives any remaining power (up to $P_{\max}$) to the robust local MMSE beams for the new $\hat{\mathbf{H}}_{a_t}$~\cite{Zafari2026CordisTWC}. The sensing beams are steered along the principal eigenvectors of the updated $\bar{\mathbf{A}}_{a_t,t}$ and projected onto the null space of the estimated UE channels of the AP. This initialization serves only as the ADMM starting point. The weights keep the CORDIS-Split point as $\bar{\mathbf{W}}$, so the previous allocation affects them only through the tracks. The consensus vectors are initialized as $\mathbf{z}_u^{(0)} = \mathcal{S}(\{\mathbf{l}_{a_t u}(\mathbf{W}_{a_t}^{(0)})\}_{a_t})$, and the duals are reset because the fading changes in every slot. In the first slot, ADMM starts from the CORDIS-Split point. Algorithm~\ref{alg:cordis_track} summarizes the procedure for one slot. In addition to the fronthaul overhead of CORDIS-ADMM~\cite{Zafari2026CordisTWC}, the tracking requires sharing of only $\mathcal{O}(\sum_t |\mathcal{A}_r(t)| + |\mathcal{A}_r|)$ real numbers per AP and slot (step~2), independent of the number of antennas.

\begin{algorithm}[t]
\caption{CORDIS-Track (slot $n$)}
\label{alg:cordis_track}
\footnotesize
\begin{algorithmic}[1]
\State \textbf{CPU:} EKF prediction; broadcast $\{\hat{\phi}_{a_t,t}, \sigma_{\phi,a_t,t}^2\}$.
\State \textbf{APs:} form $\bar{\mathbf{A}}_{a_t,t}$~\eqref{eq:tapered_A}, the CORDIS-Split point $\bar{\mathbf{W}}_{a_t}$ (CPU power allocation~\cite{Zafari2026CordisTWC}), and $\mathbf{W}_{a_t}^{(0)}$; report their contributions to $\bar{E}_{a_r,t}$ and $\bar{c}_{a_r}$, and $\mathbf{l}_{a_t u}(\mathbf{W}_{a_t}^{(0)})$.
\State \textbf{CPU:} compute~\eqref{eq:urgency} and~\eqref{eq:weights}; broadcast $\{\varpi_{a_t,t}, \kappa_{a_r}\}$; set $\mathbf{z}_u^{(0)}$, $\boldsymbol{\nu}_u^{(0)}$.
\For{$k = 0, 1, \dots$ until the stopping rule holds}
    \State \textbf{APs (parallel):} solve~\eqref{eq:P_local}; send $\{\mathbf{l}_{a_t u}\}_u$.
    \State \textbf{CPU:} solve~\eqref{eq:P_cpu} $\forall u$; $\boldsymbol{\nu}_u \leftarrow \boldsymbol{\nu}_u + \mathcal{S}_u - \mathbf{z}_u$; broadcast residuals.
\EndFor
\State Transmit the returned point; receive APs send the measurements and SCNRs of detected targets.
\State \textbf{CPU:} EKF update~\eqref{eq:info_update}.
\end{algorithmic}
\end{algorithm}

%% file: sec_4_results.tex

\section{Numerical Results}
\label{sec:results}

We consider $N_{\mathrm{ap}} = 10$ APs at a height of 10\,m evenly spaced on a circle of radius 650\,m, of which seven are transmitters and three are receivers. Each AP has a 16-element uniform circular array with half-wavelength spacing ($M_t = M_r = 16$). The carrier frequency is 3.5\,GHz, the bandwidth is 20\,MHz, and $N_{\mathrm{ue}} = 4$ UEs at random positions within 1\,km of the center require $\gamma_u = 5$\,dB. We use the 3GPP urban microcell channel and clutter model of~\cite{Zafari2026CordisTWC} with a clutter-to-noise ratio of $-10$\,dB; the other system parameters follow~\cite{Zafari2026CordisTWC}. Each episode has 60 slots of $\Delta T = 0.5$\,s, and each slot contains one optimized coherence block with $\tau_d = 100$ sensing symbols (7.1\, ms). In~\eqref{eq:meas_cov}, $B_{\mathrm{rms}} = 20\,\mathrm{MHz}/\sqrt{12}$ and $T_{\mathrm{rms}} = 7.1\,\mathrm{ms}/\sqrt{12}$. There are $N_t$ drone targets that fly at an altitude of 40\,m. They start within 600\,m of the center with speeds between 10 and 20\,m/s, turn back when they move beyond 800\,m, and are driven by acceleration noise with $\sigma_{a,t} = 1.5$\,m/s$^{3/2}$. The tracker does not model turns. Tracks start with position and velocity errors of standard deviation 5\,m and 3\,m/s. Each target is illuminated by its four nearest transmit APs and observed by its closest receive AP. The average RCS is 1\,m$^2$ and $\gamma_{\mathrm{det}} = 13$\,dB, which makes the scenario demanding. We use $D_{\max} = 15$\,m, $K_{\mathrm{loss}} = 3$, $Q = 32$, and $\kappa = 1$. ADMM starts with $\rho = 100$ and runs for at most $n_{\max} = 250$ rounds. We report the track failure probability $P_{\mathrm{fail}}$ and the root-mean-square error (RMSE) over the tracked target-slots. All schemes see the same 600 episodes per point, and we provide 95\% bootstrap intervals and sign tests on paired episodes.

\begin{figure}[t]
\centering
\includegraphics[width=\columnwidth]{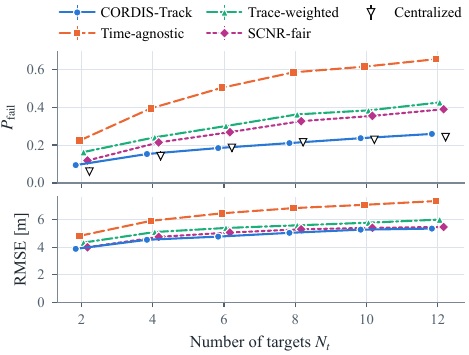}
\caption{Track failure probability (top) and position RMSE over the target-slots tracked by all schemes (bottom) versus the number of targets, with 95\% confidence intervals (many of which are smaller than the plot markers). Time-agnostic denotes time-agnostic CORDIS-ADMM. The centralized solution, shown only at the top, uses 200 episodes per point.}
\label{fig:track}
\vspace{-2mm}
\end{figure}

We compare CORDIS-Track with the following schemes: (i)~time-agnostic CORDIS-ADMM~\cite{Zafari2026CordisTWC}, with equal target weights, beams steered to the predicted angles, and a global clutter penalty; (ii)~a trace-weighted version of (i), with weights proportional to $\mathrm{tr}(\mathbf{P}_{t,\mathrm{pos}}[n|n-1])$; (iii)~SCNR-fair, which replaces the urgency of CORDIS-Track by $1/\max(\bar{m}_{a_r,t}, 10^{-3}\gamma_{\mathrm{det}})$, so that it balances the SCNRs without regard to the track urgency; and (iv)~a centralized solution of~\eqref{eq:P_global} by SCA from the CORDIS-Split point for the first 200 episodes. All ADMM-based approaches use the same tracker and the same temporal warm start.

\begin{figure}[t]
\centering
\includegraphics[width=\columnwidth]{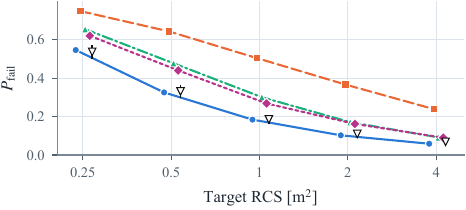}
\caption{Track failure probability versus the average RCS of the targets for $N_t = 6$, with 95\% confidence intervals and the markers of Fig.~\ref{fig:track}. The centralized solution uses 150 to 200 episodes per point.}
\label{fig:rcs}
\end{figure}

Fig.~\ref{fig:track} shows that CORDIS-Track has \res{red-ta-min}\% to \res{red-ta-max}\% fewer track failures than time-agnostic CORDIS-ADMM and \res{red-sf-min}\% to \res{red-sf-max}\% fewer than SCNR-fair for all $N_t$ ($p \le \res{red-p-max}$). It also achieves a lower RMSE, for example, \res{ct-nt12-rmse}\,m compared with \res{ta-nt12-rmse}\,m at $N_t = 12$. Of the difference between time-agnostic CORDIS-ADMM and CORDIS-Track, SCNR-fair recovers \res{sf-gap-closed-min}\% to \res{sf-gap-closed-max}\%, and the urgency weights account for the rest. With unit weights and the same structure (sum SCNR), the failure probability is close to that of time-agnostic CORDIS-ADMM, namely \res{sum-nt8-pfail} compared with \res{sum-ta-nt8-pfail} at $N_t = 8$. Without the angular averaging or the detection-aware information, $P_{\mathrm{fail}}$ at $N_t = 8$ changes by at most \res{abl-nopd-1-change}\% of its value (episode-level $p \ge 0.05$). The averaging matters little here because $\sigma_{\phi,a_t,t}$ is much smaller than the beamwidth. The centralized solution has only \res{cen-gap-pp-min} to \res{cen-gap-pp-max} percentage points fewer failures on the same episodes (95\% intervals from \res{cen-gap-ci-lo} to \res{cen-gap-ci-hi} points).

\begin{table}[t]
\centering
\caption{Failure, QoS, and overhead per slot at $N_t = 6$ (time on one laptop core; SCA iterations in parentheses)}
\label{tab:overhead}
\setlength{\tabcolsep}{3pt}
\footnotesize
\begin{tabular}{@{}lccccc@{}}
\toprule
Scheme & $P_{\mathrm{fail}}$ & QoS met & Rounds & Fronthaul & Time \\
 & & [\%] & per slot & [k reals] & [s] \\
\midrule
CORDIS-Track & 0.184 & 99.94 & 106 & 130 & 0.43 \\
\quad cold start & 0.179 & 99.52 & 111 & 136 & 0.41 \\
\quad no stagnation stop & 0.187 & 99.94 & 182 & 224 & 0.52 \\
Time-agnostic & 0.504 & 99.96 & 104 & 128 & 0.38 \\
SCNR-fair & 0.269 & 99.93 & 106 & 131 & 0.41 \\
Centralized & 0.186 & 100.00 & (9) & n/a & 9.31 \\
\bottomrule
\end{tabular}
\\[2pt]\parbox{0.96\columnwidth}{\footnotesize Cold start and no stagnation stop: 300 episodes; centralized: 200 episodes; other rows: 600 episodes.
On the same episodes, CORDIS-Track has $P_{\mathrm{fail}} = 0.188$ and $0.196$, respectively.
}
\vspace{-2mm}
\end{table}

Fig.~\ref{fig:rcs} shows that the gain holds over the range of RCS values. To reach the failure probability of CORDIS-Track, time-agnostic CORDIS-ADMM needs \res{rcs-gain-db-0.25}\,dB more RCS at 0.25\,m$^2$, \res{rcs-gain-db-0.5}\,dB more at 0.5\,m$^2$, and more than 6\,dB at 1\,m$^2$, by linear interpolation of $P_{\mathrm{fail}}$ in dB of RCS. CORDIS-Track remains within 2 percentage points of the centralized solution for all RCS values.
As Table~\ref{tab:overhead} shows, CORDIS-Track needs about the same number of ADMM rounds and the same fronthaul load as time-agnostic CORDIS-ADMM. On one core of an Apple M3 Pro, its computation per slot takes \res{t1-c1_nt6-cordis-track-time}\,s, without fronthaul latency, compared with \res{t1-c1c_nt6-centralized-time}\,s for the centralized solution. In the runs of Fig.~\ref{fig:track}, all ADMM-based schemes meet the SINR targets of all UEs, conditioned on the channel estimates, in at least \res{qos-min}\% of the slots. The stagnation test reduces the number of rounds by \res{stall-saving}\% without changing $P_{\mathrm{fail}}$. The temporal warm start reduces the number of rounds by \res{warm-saving}\% and mainly improves QoS feasibility.
With cold starts, the QoS constraints are violated in 0.48\% of the slots, and $P_{\mathrm{fail}}$ is slightly lower on the same 300 episodes (\res{abl-cold-pa} compared with \res{abl-cold-pb} with the warm start, $p = \res{abl-cold-p}$).

%% file: sec_5_conc.tex

\section{Conclusion}
\label{sec:conclusion}

We proposed CORDIS-Track, a distributed beamforming and power allocation algorithm that weights the sensing utility of each target by an urgency parameter derived from the predicted error covariance of its track. In a demanding urban scenario, it has \res{red-ta-min}\% to \res{red-ta-max}\% fewer track failures than time-agnostic CORDIS-ADMM at a comparable overhead, and about two-thirds of this gain can also be obtained by balancing the SCNRs. Future work includes multi-slot allocation, the fusion of all bistatic pairs, and joint scheduling.